\documentclass{aa}  
\usepackage{natbib}
\usepackage{xcolor}
\usepackage{graphicx}
\usepackage{csquotes}
\usepackage{txfonts}
\usepackage{makecell}
\usepackage{hyperref}
\usepackage{float}
\usepackage{tablefootnote}
\usepackage{lipsum}
\usepackage{caption}
\usepackage{gensymb}
\usepackage{afterpage}
\usepackage{subcaption}
\usepackage{multirow}
\usepackage{siunitx}
\usepackage{mathrsfs}
\usepackage{lipsum}
\usepackage{arydshln}
\usepackage{comment}
\usepackage{oplotsymbl} 
\usepackage{lscape}
\newcommand{\dd}{\mathrm{d}}
\newcommand{\ee}{\mathrm{e}}

\newcommand{\rev}[1]{{#1}}
\begin{document}

   \title{Doppler-induced photometric variability in unequal-mass binaries and Galactic centre objects as its limiting case}

   \author{Jakub Vysko\v{c}il 
            \and
          Michal Zaja\v{c}ek 
          \and 
          Petr Kurf\"{u}rst
          }

   \institute{
     Department of Theoretical Physics and Astrophysics, Masaryk University, Kotlá\v{r}ská 267/2, 611~37 Brno, Czech Republic
              \email{skipijakub@seznam.cz}
             }

   \date{Received XX; accepted XX}

  \abstract
{\rev{The radial motion of astrophysical sources modifies their observed spectral energy distributions through relativistic Doppler beaming, potentially producing measurable photometric variability.}}
{\rev{We investigate the wavelength dependence of Doppler-induced photometric variability in binaries and objects orbiting supermassive black holes, and explore its potential for identifying candidate dormant black-hole binaries.}}
{\rev{We apply relativistic transformations of spectral flux density to thermal emission models. For unresolved binaries, we combine the component fluxes and introduce a bolometrically defined characteristic temperature as an approximate guide to passband selection. We derive limiting orbital periods and velocities using the Roche-lobe constraint.}}
{\rev{Representative main-sequence binaries exhibit peak-to-peak variations of several millimagnitudes, including approximately 0.003 mag for a K0V + M0V binary at 573--583 nm. Our illustrative thermal model of Cen X-3, which hosts an accreting neutron star, yields approximately 0.014 mag in the 5--30 keV band. For S2 in the Galactic centre, we obtain 0.024 mag in the $K$ band; dusty objects may exhibit larger fractional variations. The limiting orbital periods of detached black-hole binaries range from less than a day for compact main-sequence companions to several years for red supergiants.}}
{\rev{Precision multi-band photometry can complement spectroscopy and astrometry in characterising orbital motion and identifying candidate dormant black-hole binaries. Detectability depends on the component spectra, orbital configuration, passband, and competing variability.}}


\titlerunning{\rev{Doppler-induced photometric variability}}
   \maketitle
%

\section{Introduction}

\rev{The observed spectral energy distribution of an astrophysical source depends on its intrinsic emission and its motion relative to the observer. Relativistic Doppler beaming modifies the spectral flux density through frequency shifts, aberration, and changes in photon arrival rates. In narrowband photometry, the displacement of prominent spectral features relative to the filter transmission profile can further modify the measured flux.}

\rev{Doppler beaming is an established photometric diagnostic of orbital motion. \citet{2007ApJ...670.1326Z} discussed its detectability with CoRoT and Kepler and compared it with ellipsoidal and reflection effects. \citet{2024ApJ...972..151Z} developed a direct method for evaluating passband-dependent beaming coefficients. Applications include Galactic centre objects \citep{2020ApJ...905L..35R,2021ApJ...915..111Z} and the non-eclipsing binary 50 Dra \citep{2025A&A...698A..48S}.}
\rev{Here we investigate the interplay between mass ratio, component spectra, and orbital velocities within a common framework, and explore limiting configurations of detached binaries hosting dormant stellar-mass black holes.}

\rev{Time-variable radial velocities are particularly relevant for photometric monitoring. Isolated high-velocity stars can instead exhibit a nearly constant photometric offset. For example, US 708 has a measured radial velocity of approximately $920\ {\rm km\,s^{-1}}$ \citep{2015Sci...347.1126G}. Sudden mass loss and natal kicks following supernova explosions may modify or disrupt binary orbits \citep{2000ASSL..254..127L}. The distribution of neutron-star kick velocities peaks at $150$--$200\ {\rm km\,s^{-1}}$ in the study of \citet{2025ApJ...989L...8D}. Neglecting a sufficiently large Doppler-induced photometric offset may bias inferred stellar parameters.}

\rev{Binary and multiple systems provide natural environments for periodic Doppler-induced variability. In X-ray binaries, the compact accretor may dominate the X-ray flux and have a larger orbital velocity than the donor. Globular clusters also host binaries containing stellar-mass black holes \citep{2018MNRAS.475L..15G,2019A&A...632A...3G}. For circular orbits, the leading-order beaming signal is sinusoidal \citep[see also][]{2026A&A...707A..94S}; eccentric orbits generally produce non-sinusoidal signals.}

\rev{Galactic nuclei provide particularly promising environments for extreme orbital velocities, with $\varv_\star\sim1300(M_\bullet/4\times10^6 M_\odot)^{1/2}(r_\star/0.01\,{\rm pc})^{-1/2}\,{\rm km\,s^{-1}}$ near a supermassive black hole (SMBH) \citep{2009ApJ...692.1075G,2013ApJ...763...78G}. The Galactic centre hosts hot S stars \citep{2003ApJ...586L.127G,2003ApJ...594..812G} and cooler dusty G objects \citep{2026ApJ..1011....9S,2024arXiv241000304Z}. Although hot stars have a stronger fractional beaming response at ultraviolet wavelengths, severe extinction limits observations in this domain. Cooler objects may exhibit a larger fractional response in the near-infrared, but detectability also depends on brightness and intrinsic variability.}

\rev{The paper is structured as follows. Section~\ref{sec:method} presents the relativistic transformations, wavelength dependence, composite spectra, and Roche-lobe constraints. Section~\ref{sec:results} presents applications to stellar and X-ray binaries, Galactic centre objects, detached black-hole binaries, and planet-hosting stars. We discuss observational prospects and limitations in Sect.~\ref{sec:discussion} and summarise our conclusions in Sect.~\ref{sec:conclusion}.}

\section{Methodology}
\label{sec:method}

\rev{We introduce the theoretical framework for calculating Doppler-induced flux and magnitude variations and identifying promising configurations for photometric monitoring.}

\subsection{\rev{Relativistic transformation of spectral flux density}}
\label{CorrSec}

\rev{The specific intensity divided by the cube of the frequency, $I_\nu/\nu^3$, is Lorentz invariant. For an unresolved, isotropically emitting source, the corresponding transformation of spectral flux density in the wavelength domain is \citep[see also][]{2024ApJ...972..151Z}}
\begin{equation}
    F(\lambda)_\text{obs}=F(\lambda D)_0D^5,
\end{equation}
where $F(\lambda D)_0$ refers to the intrinsic flux distribution, where the wavelength $\lambda$ is multiplied by the factor $D$
\begin{equation}
    D=\frac{\sqrt{1-\frac{\varv^2}{c^2}}}{1+\frac{\varv_\text{rad}}{c}},
\end{equation}
where $\varv$ is the total velocity of the observed object, $\varv_\text{rad}$ is the radial velocity, and $c$ is the speed of light. The factor $D$ can also be rewritten as
\begin{equation}
    D=\frac{1}{\gamma\left(1+\frac{\varv_\text{rad}}{c}\right)},
\end{equation}
where $\gamma=1/\sqrt{1-\frac{\varv^2}{c^2}}$ is the Lorentz factor. Finally, applying this to the Planck's distribution law \citep{1901AnP...309..553P}, we obtain
\begin{equation}
    B_\lambda=\frac{2hc^2}{\lambda^5}\frac{1}{\exp\left(\frac{hc}{k_\text{B}TD\lambda}\right)-1},
\end{equation}
\rev{where $h$ is Planck's constant, $T$ is the blackbody temperature, and $k_\text{B}$ is the Boltzmann constant. Positive radial velocities denote recession. For a spherical emitter of radius $R$ at distance $d$, the band-integrated energy flux is}
\begin{equation}
    \rev{F_X=\pi(R/d)^2\int_{\lambda_1}^{\lambda_2}S_X(\lambda)B_\lambda\,\dd\lambda.}
\end{equation}
\rev{We adopt idealised rectangular passbands, with transmission $S_X=1$ inside the selected interval and zero outside. The geometrical factor cancels in relative flux variations for a single source but must be retained for composite systems. Photon-counting predictions additionally require photon weighting and the instrumental response. We integrate numerically using SciPy \citep{virtanen2020scipy}.}

\subsection{\rev{Radial-velocity-induced magnitude variations}}
\label{VarSect}

In a binary system, the periodic change of radial velocity leads to a periodic change in the observed flux density as well as in the observed apparent magnitude. However, the binary system or its centre of mass as a whole can move with radial velocity towards us. Combining the effects of both components of the radial velocity leads to the altered observed apparent magnitude $m_\text{obs}$,
\begin{equation}
    m_\text{obs}=\Delta m_\text{orb}+\Delta m_\text{COM}+m_\text{rest},
\end{equation}
where $\Delta m_\text{orb}$ are variations due to the orbital velocity. When compared to the flux of the whole system with the radial velocity towards us, we have, 
\begin{equation}
    \Delta m_\text{orb}=-2.5\log\left[\frac{F_\text{orb}(\varv_\text{COM}+\varv_\text{orb})}{F_\text{COM}(\varv_\text{COM})}\right]\,.
\end{equation}
Then $\Delta m_\text{COM}$ is the difference between the observed apparent magnitude for an object with radial velocity and that at rest,
\begin{equation}
    \Delta m_\text{COM}=-2.5\log\left[\frac{F_\text{COM}(\varv_\text{COM})}{F_\text{rest}(\varv_\text{COM}=0)}\right]\,.
\end{equation}
The term $m_\text{rest}$ is the apparent magnitude of the object with no radial velocity with respect to the observer,
\begin{equation}
    m_\text{rest}=-2.5\log\left[\frac{F_\text{rest}(\varv_\text{COM}=0)}{F_0(m_{\rm X}=0)}\right],
\end{equation}
where $F_0(m_{\rm X}=0)$ is the flux density of the object with the apparent magnitude in the photometric filter $m_{\rm X}=0$. However, in our calculations, we will use the total change $\Delta m_\text{tot}$ of the observed apparent magnitude defined as
\begin{equation}
    \boxed{\Delta m_\text{tot}=\Delta m_\text{orb}+\Delta m_\text{COM}=-2.5\log\left[\frac{F_\text{orb}(\varv_\text{COM}+\varv_\text{orb})}{F_\text{rest}(\varv_\text{COM}=0)}\right] .}
\end{equation}
\rev{We approximate the systemic and orbital velocities by their vector sum at non-relativistic speeds. We focus on kinematic Doppler effects and neglect gravitational redshift and other relativistic corrections to the orbital dynamics.}

\rev{For a blackbody, the first-order monochromatic response follows directly from $B_\lambda(TD)$ and $D\simeq1-\varv_\text{rad}/c$:
\begin{equation*}
 \frac{\Delta F_\lambda}{F_\lambda}\simeq-\frac{\varv_\text{rad}}{c}\mathcal B_\lambda,\quad
 \mathcal B_\lambda=\frac{x}{1-e^{-x}},\quad x=\frac{hc}{\lambda k_\text{B}T}.
\end{equation*}
The magnitude response is $\Delta m_\lambda\simeq(2.5/\ln10)(\varv_\text{rad}/c)\mathcal B_\lambda$. This approximation requires a sufficiently small fractional flux change.}

\subsection{\rev{Wavelength dependence of Doppler beaming}}
\begin{figure}[h!]
    \centering
    \includegraphics[width=\linewidth]{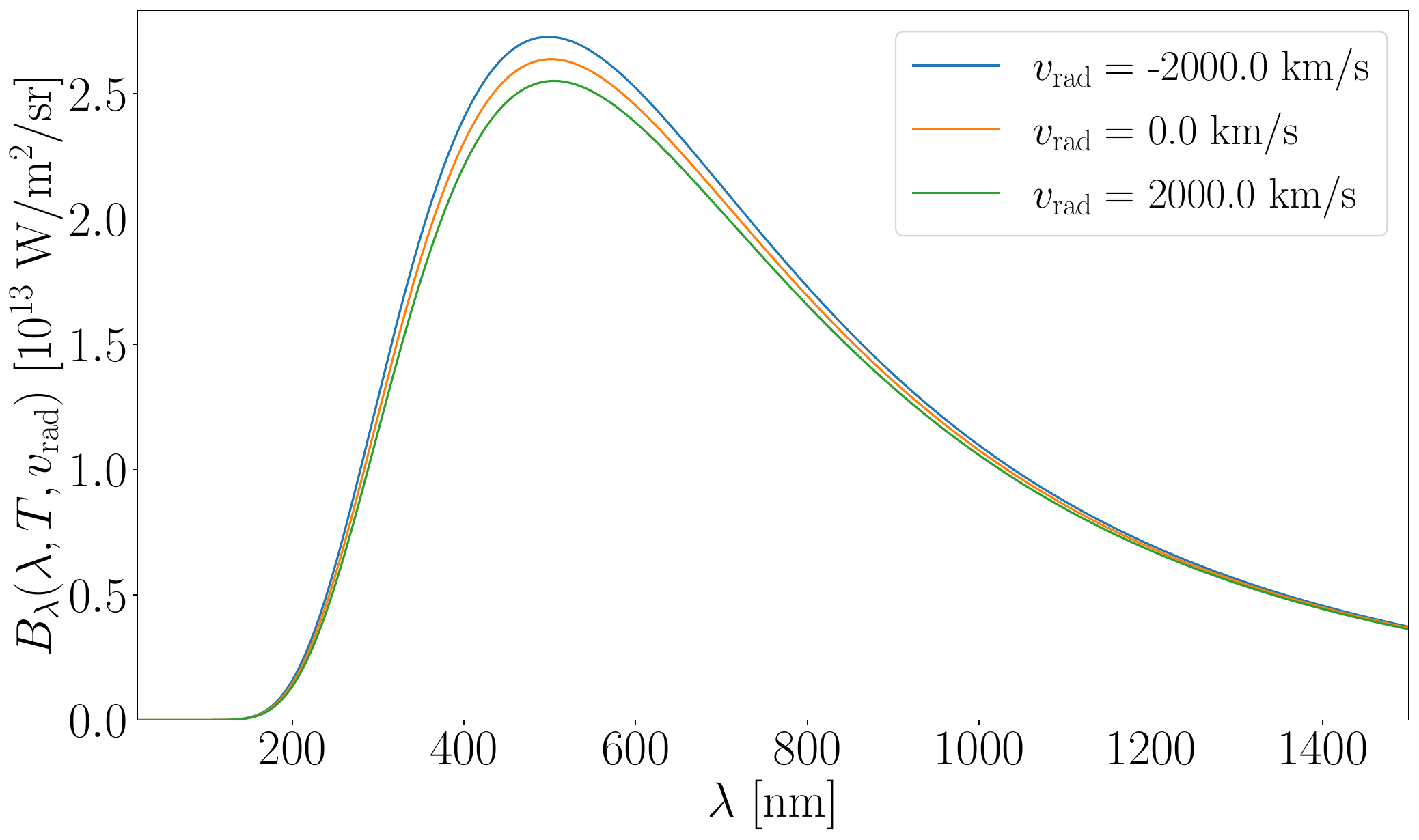}
    \caption{Planck's distribution law for the black body with the effective temperature of $T=5\,778$ K (corresponding to the effective temperature of the Sun) and with three different radial velocities depicted by the lines with different colours.}
    \label{PLComFig}
\end{figure}

In Sect. \ref{CorrSec}, we determined the corrections for Planck's distribution law. The question that arises is how much the radial velocity affects the observed spectrum. In Fig.~\ref{PLComFig}, we can see that the spectrum is modified in a different way across the whole wavelength range. The chosen radial velocities represent extreme cases that occur within the galaxy, in particular close to the supermassive black hole in galactic nuclei. We can also see that the peak value is slightly shifted due to the corrections.

\begin{figure}[h!]
    \centering
    \includegraphics[width=\linewidth]{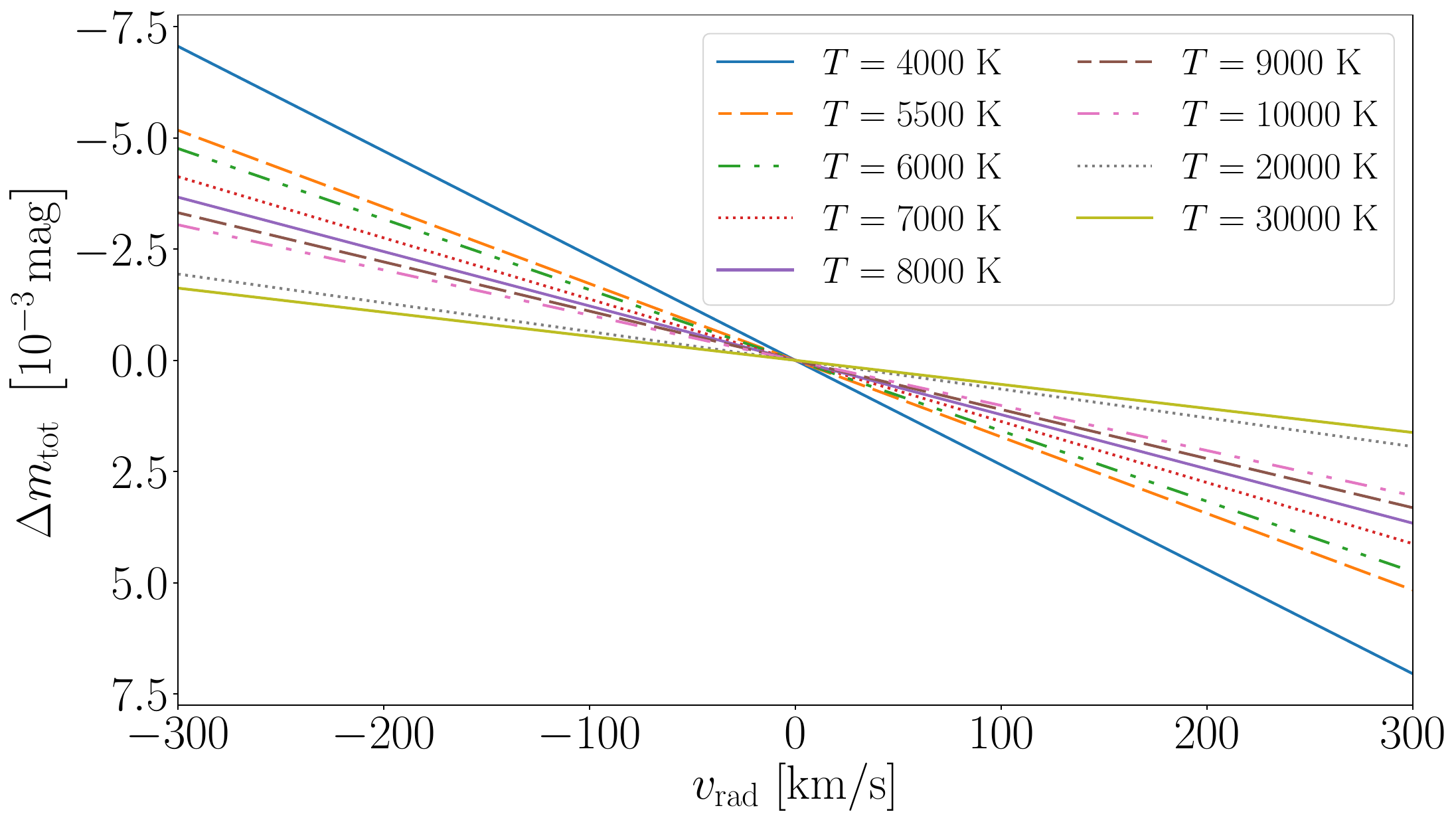}
    \caption{The relation between the total change of apparent magnitude  $\Delta m_\text{tot}$ and the radial velocity $\varv_\text{rad}$ in the photometric filter given by the wavelength range $\lambda\in(550,560)$ nm for various effective temperatures in the range $T\in(4\,000,30\,000)$ K. Each temperature corresponds to a different line style and the colour.}
    \label{HPposuvFig}
\end{figure}

Let us now model how the radial velocity affects the observed apparent magnitude or in other words, $\Delta m_\text{tot}$. In Fig. \ref{HPposuvFig}, the chosen range of radial velocities corresponds to radial velocities mainly observed in binary systems. We test various temperatures across effective temperatures of main-sequence stars. For each temperature, the change is computed in different parts of the spectral distribution. From these results, one can deduce that there are wavelengths for which the change can be neglected; however, for some it should be taken into consideration.

\begin{figure}[h!]
    \centering
    \includegraphics[width=\linewidth]{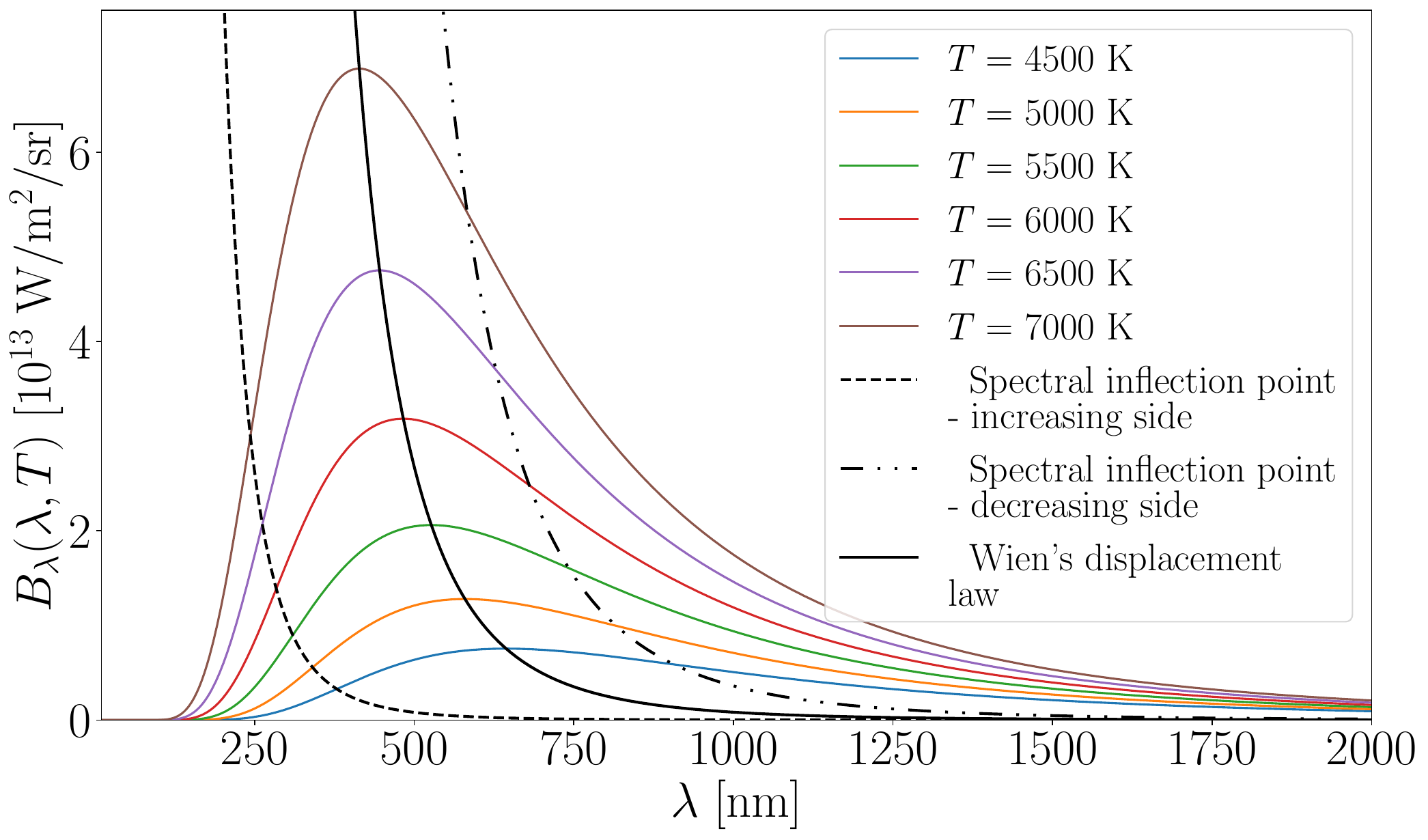}
    \caption{\rev{Planck spectra for different temperatures. The solid black line marks the Wien peak; dashed and dash-dotted lines mark the spectral inflection points on either side, which represent the heuristic criterion for choosing the most suitable passband.}}
    \label{HEFig}
\end{figure}

\rev{The fractional response increases towards short wavelengths, but the available flux decreases exponentially in the Wien regime. Detectability therefore depends on photon statistics, extinction, throughput, and noise. As a heuristic guide to passband selection near the spectral maximum, we determine the inflection points of the Planck function:}
\begin{equation}
    \frac{\dd^2 B_\lambda}{\dd \lambda^2}=0.
\end{equation}
This leads to the following equation,
\begin{equation}
\label{Numeq}
    \eta^2\ee^\eta\left(\ee^\eta+1\right)-12\eta\ee^\eta\left(\ee^\eta-1\right)+30\left(\ee^\eta-1\right)^2=0,
\end{equation}
where $\eta$ is defined as,
\begin{equation}
    \eta \equiv \frac{hc}{k_\text{B}TD\lambda}.
\end{equation}
\rev{The equation admits two positive solutions.} One solution is in the red part of the spectrum
\begin{equation}
\label{V}
    \boxed{\lambda TD=\mathscr{V}\approx4.083\times10^{-3}\ \si{m\cdot K}}
\end{equation}
and one located on the blue side of the spectra
\begin{equation}
\label{J}
    \boxed{\lambda TD=\mathscr{J}\approx1.704\times10^{-3}\ \si{m\cdot K}.}
\end{equation}
While deriving the numerical setup, Eq. (\ref{Numeq}), one obtains a correction for the Wien's displacement law
\begin{equation}
\label{Wien}
    \lambda TD=b,
\end{equation}
\rev{where $b$ is Wien's displacement constant. The interval between the inflection points provides a heuristic guide to selecting passbands near the spectral maximum (Fig.~\ref{HEFig}), rather than a universal optimum for detecting Doppler beaming.}

\subsection{\rev{Characteristic temperature of unresolved binaries}}
While observing binary stars, in many cases we are not able to resolve both components. Hence we observe it as one object. Each companion contributes a different amount of flux density that is given both by the effective temperature and its surface area. For example, white dwarfs can be very hot, up to several $\sim 10^5$ K \citep{2023MNRAS.519.2321J}. However, their radius is mostly a~few percent of the Solar radius, $\sim 0.7-2\ \%\ \si{R_\odot}$ \citep{1979ApJ...228..240S}. Hence, if we want to study such a composite binary system, we would like to optimise the selection of the photometric filter depending on the system's effective temperature. The system's effective temperature can be defined as the effective temperature that corresponds to the total luminosity of the system with the same area
\begin{equation}
    4\pi\left(R_1^2+R_2^2\right)\sigma T_\text{sys}^4=4\pi\sigma\left(R_1^2T_1^4+R_2^2T_2^4\right),
    \label{eq_eff_temp}
\end{equation}
where $\sigma$ is the Stefan--Boltzmann constant. From Eq.~\ref{eq_eff_temp}, we obtain the weighted arithmetic mean, whose fourth root corresponds to the system's effective temperature
\begin{equation}
\label{Tsys}    \boxed{T_\text{sys}=\left(\frac{\rev{R_1^2T_1^4+R_2^2T_2^4}}{R_1^2+R_2^2}\right)^{1/4}.}
\end{equation}
\rev{The quantities $R_1$, $R_2$, $T_1$, and $T_2$ denote the component radii and effective temperatures. The characteristic temperature is bolometrically defined; a sum of two Planck spectra is not generally a Planck spectrum. For spherical blackbody components, the combined monochromatic flux is
\begin{equation*}
 F_{\lambda,\rm tot}=\frac{\pi}{d^2}\left[R_1^2B_\lambda(T_1D_1)+R_2^2B_\lambda(T_2D_2)\right].
\end{equation*}
At first order, writing $F_i$ for the rest-frame flux in the chosen band and $\mathcal B_i$ for the corresponding flux-weighted beaming coefficient, we obtain
\begin{equation*}
 \frac{\Delta F_{\rm tot}}{F_{\rm tot}}\simeq-\frac{F_1\mathcal B_1v_{r,1}+F_2\mathcal B_2v_{r,2}}{c(F_1+F_2)}.
\end{equation*}
The centre-of-mass condition implies cancellation of the first-order orbital signal when $F_1\mathcal B_1/M_1=F_2\mathcal B_2/M_2$. Thus the mass ratio alone does not determine the amplitude. In X-ray binaries, the donor may dominate optical emission while the compact accretor dominates the X-ray band.}

\subsection{\rev{Orbital constraints for dormant black-hole binaries}}
\label{HBH}
\rev{Detecting dormant stellar-mass black holes is important for constraining compact-remnant populations and binary evolution. Astrometric discoveries with Gaia \citep{2016A&A...595A...1G} include Gaia BH1 \citep{2023MNRAS.518.1057E}, Gaia BH2 \citep{2023MNRAS.521.4323E}, and Gaia BH3 \citep{2024A&A...686L...2G}. There are even more candidates identified in the release DR4 \citep{gaiacollaboration2026gaiadatarelease4}. From the new dataset, BH4, BH17, BH22 and BH27 could be relevant sources for this study. Photometric beaming may complement astrometry and spectroscopy in such systems. To estimate the largest orbital velocities in detached circular binaries, we consider the limiting configuration in which the luminous star fills its Roche lobe. Using the approximation of \citet{1983ApJ...268..368E}, the minimum orbital period is}
\begin{equation}
\label{Pmin}
    P_\text{min}=2\pi\left[\frac{R_\text{L}^3}{G(M_1+M_2)}\right]^{1/2}\left[\frac{0.6q^{2/3}+\ln\left(1+q^{1/3}\right)}{0.49q^{2/3}}\right]^{3/2},
\end{equation}
where $R_\text{L}$ is the radius of the stellar companion and $q$~is defined as the ratio of the stellar companion mass $M_2$ to the black hole mass $M_1$, i.e., $q=M_2/M_1$. For the close and the almost edge-on ($i\approx90\degree$) case, we can approximate it as a circular orbit to obtain an estimate of the maximum radial velocity for the stellar companion, which sets the photometric variation we can attempt to detect,
\begin{equation}
\label{vradmax}
    \varv_2=\frac{1}{1+q}\left[\frac{G(M_1+M_2)}{R_\text{L}}\frac{0.49q^{2/3}}{0.6q^{2/3}+\ln\left(1+q^{1/3}\right)}\right]^{1/2}.
\end{equation}
\rev{Equations~(\ref{Pmin}) and (\ref{vradmax}) describe the limiting circular configuration at Roche-lobe filling. Strictly detached systems have larger separations. The radial-velocity semi-amplitude is $K_2=\varv_2\sin i$. Wind-fed accretion may occur even without Roche-lobe overflow \citep{2015A&A...575A...5C,2025A&A...702A.233L}; the derived velocities are therefore dynamical upper limits, not guarantees of dormancy.}

\section{Results}
\label{sec:results}

\subsection{\rev{Photometric variability in binaries}}
Many stars are gravitationally bound in binary, triple and even higher-order multiple stellar systems \citep[see e.g.][]{2025MNRAS.538.1160K,2026A&A...712A..30J}. The fraction of stars in binary systems depends on their spectral type \citep{Duch_ne_2013}. Bound binary stars with a convenient orientation in space could lead to observable high radial velocities, and hence even to a high variation in the observed apparent magnitude.

\subsubsection{\rev{Main-sequence binaries}}
\begin{figure*}[h!]
    \centering
    \includegraphics[width=0.49\linewidth]{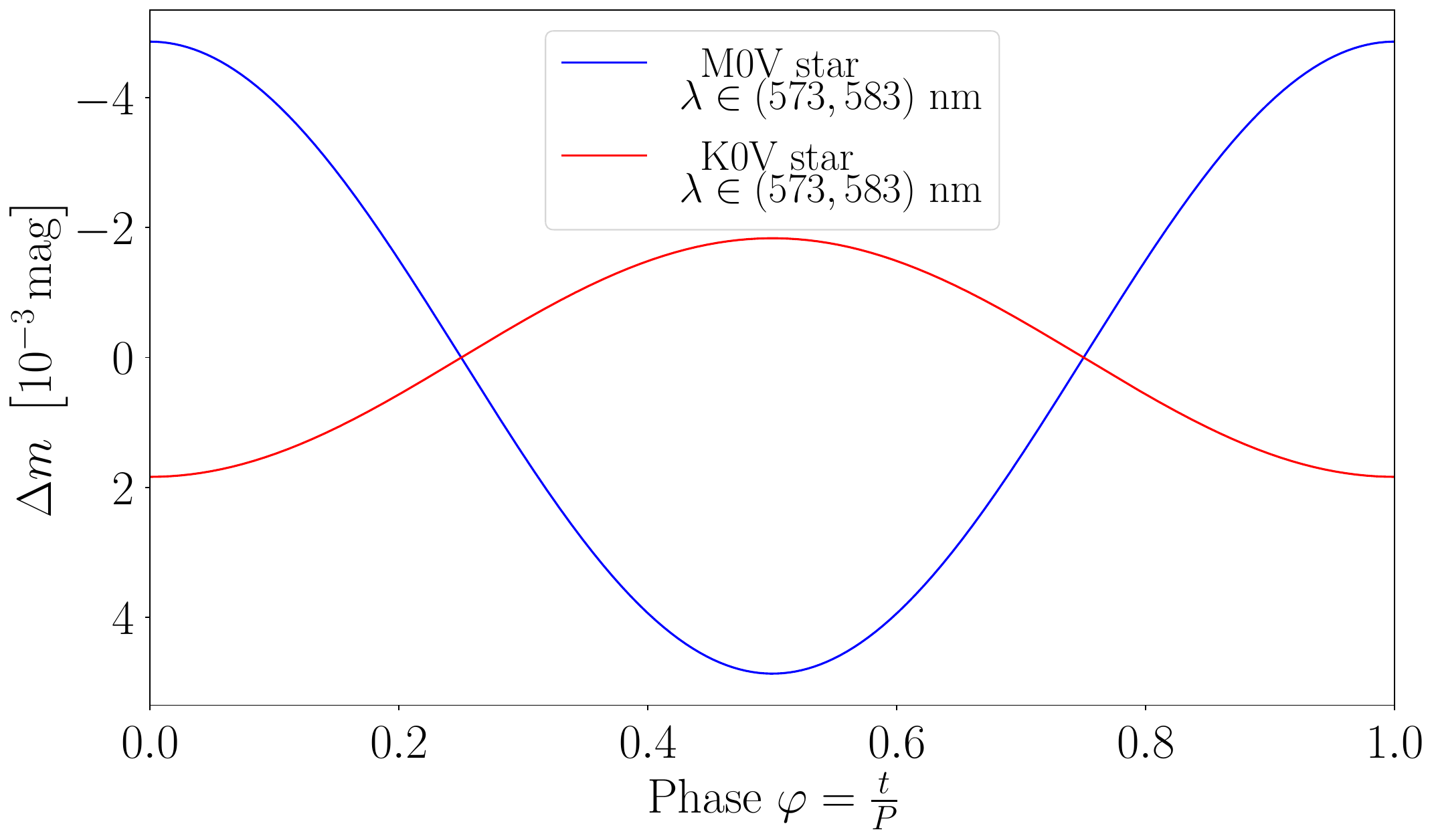}
    \includegraphics[width=0.49\linewidth]{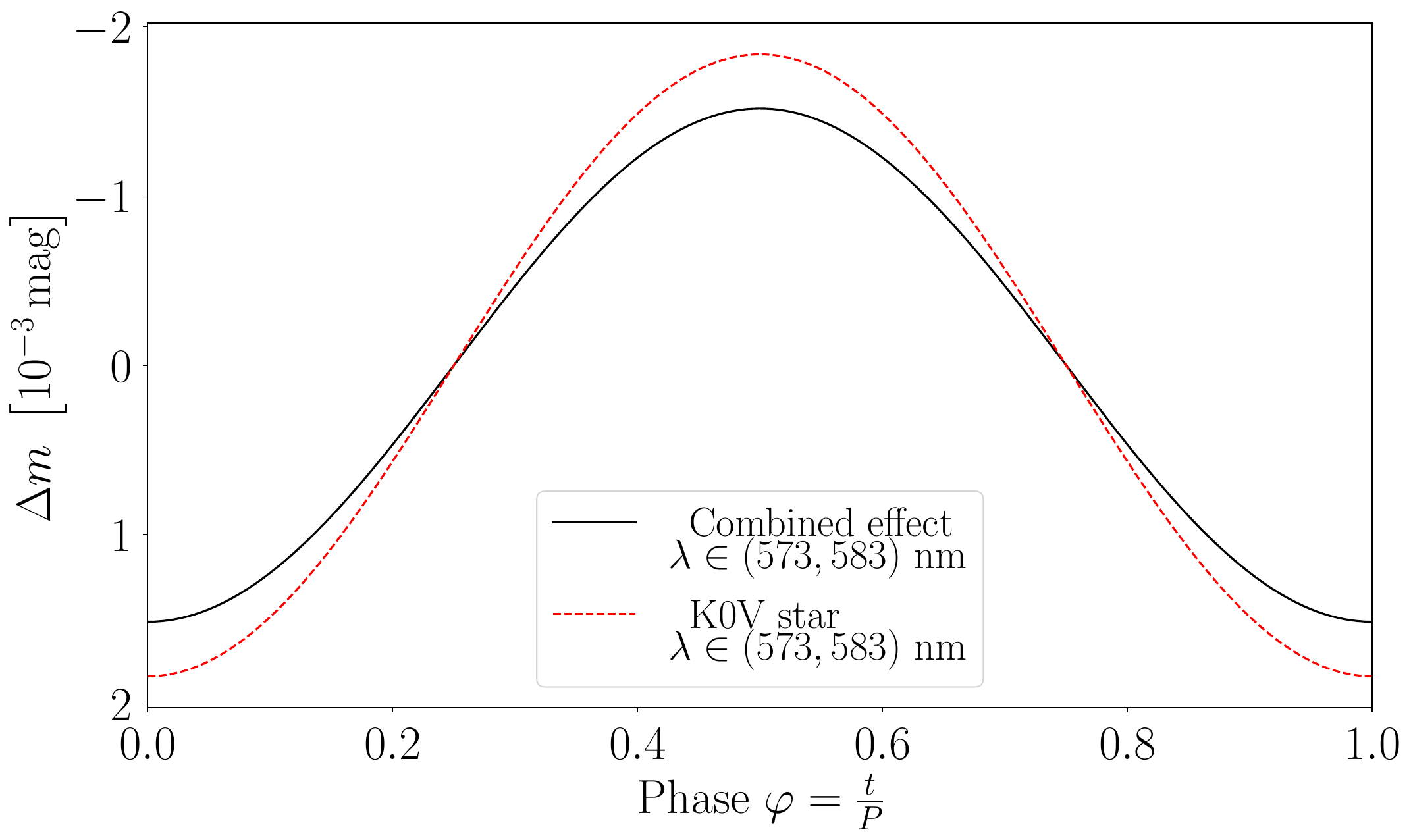}
    \includegraphics[width=0.49\linewidth]{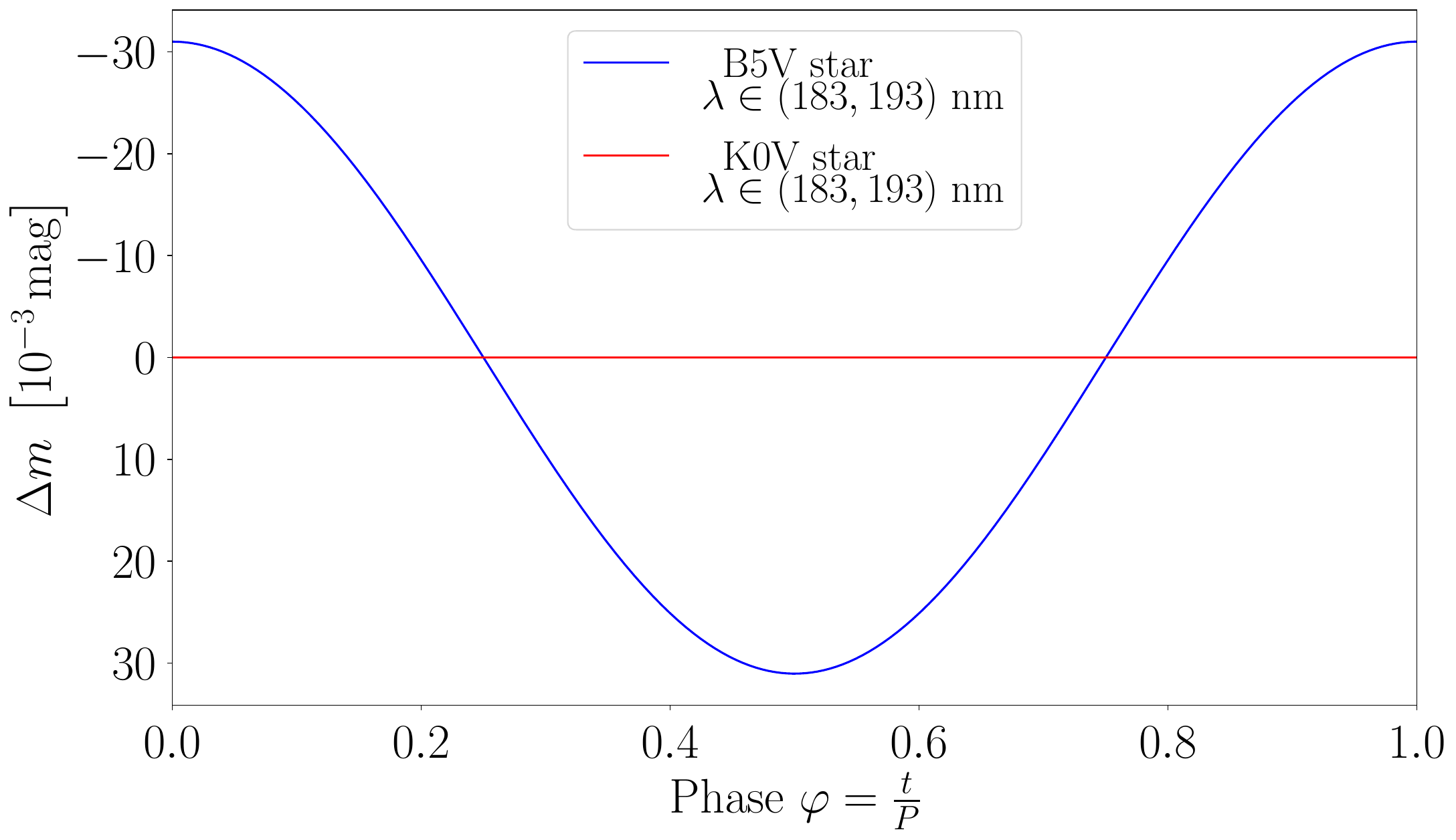}
    \includegraphics[width=0.49\linewidth]{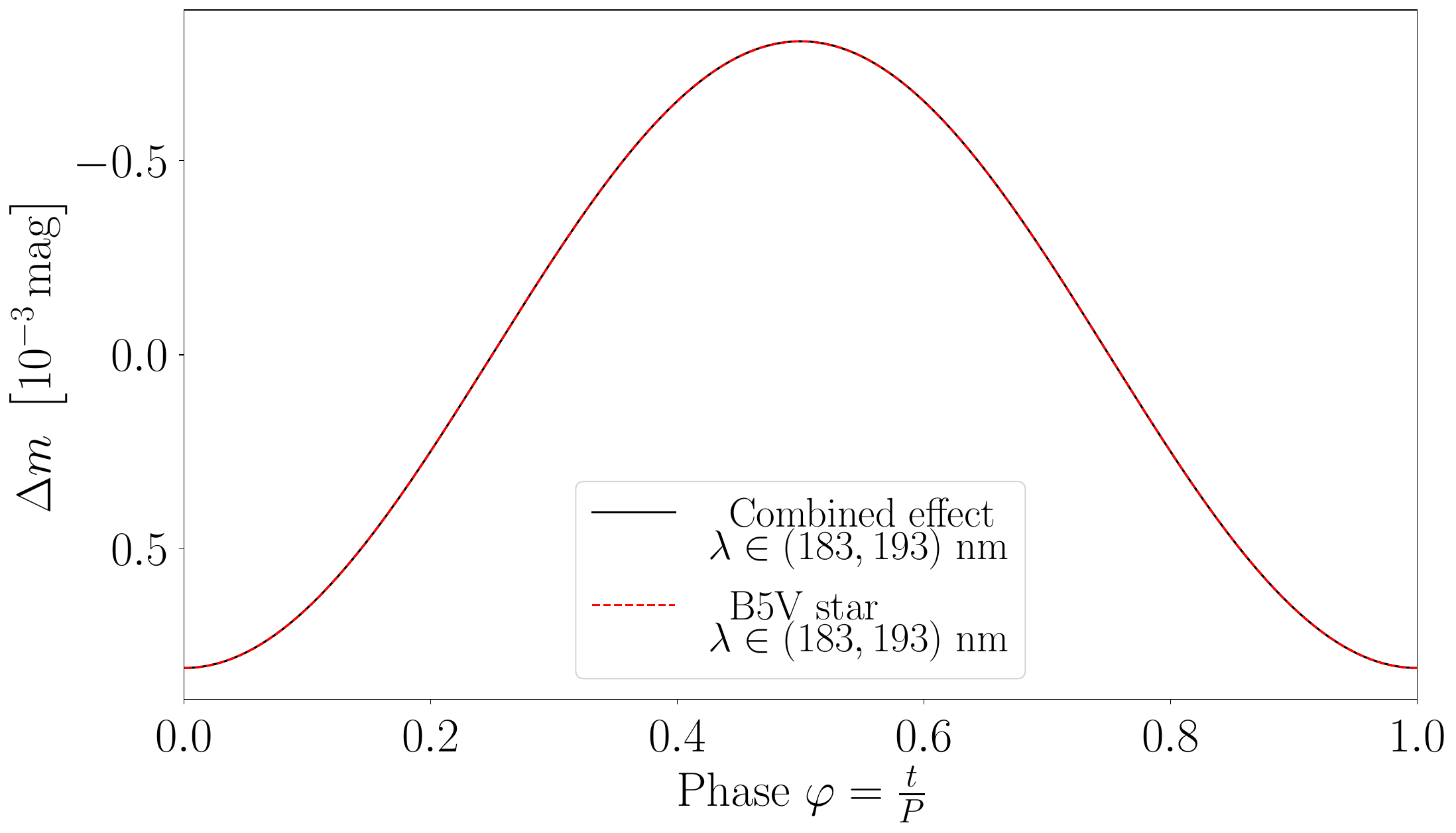}
    \includegraphics[width=0.49\linewidth]{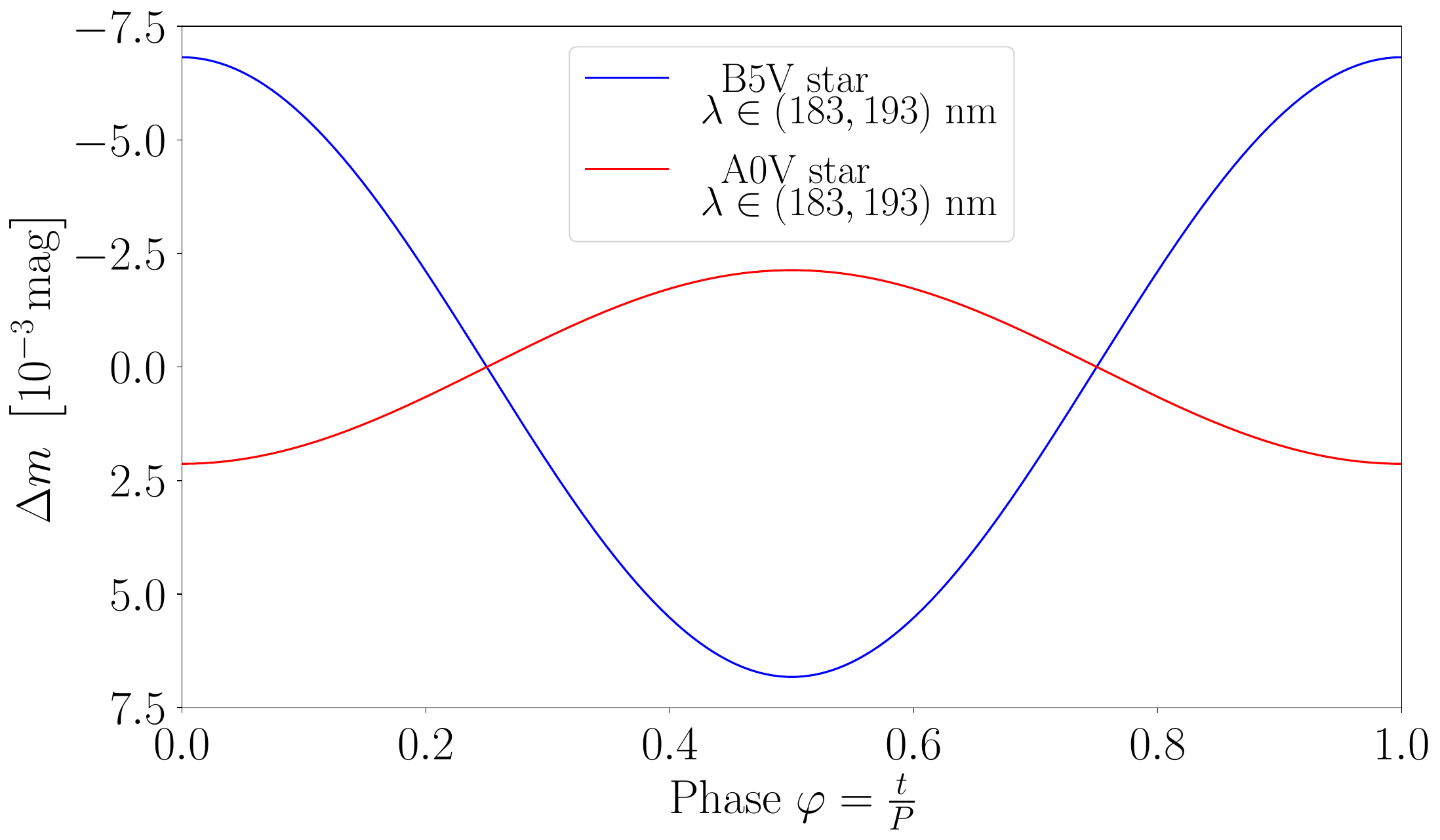}
    \includegraphics[width=0.49\linewidth]{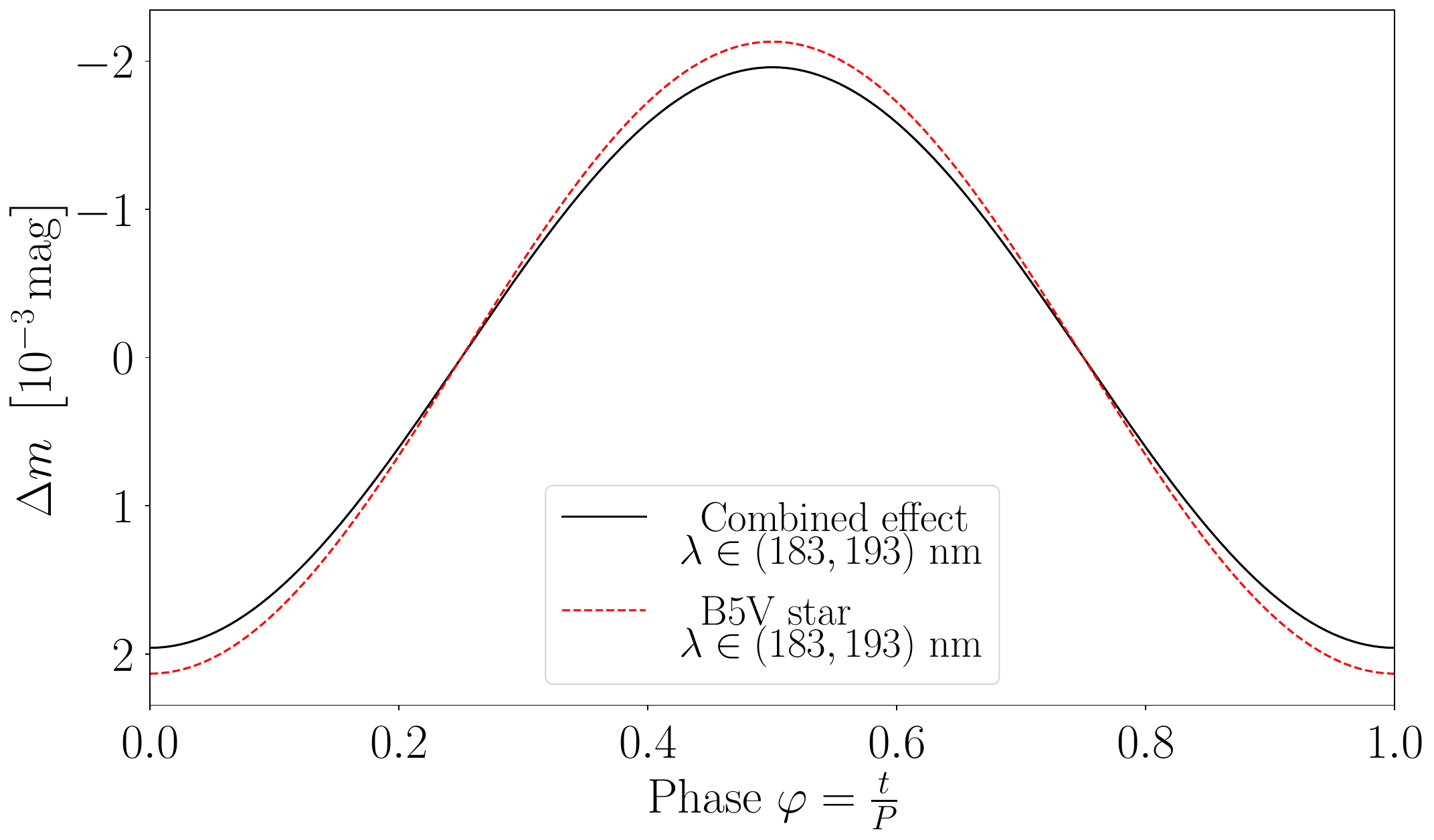}
    \caption{\rev{Predicted beaming variations for K0V + M0V (top, 10 h), B5V + M0V (middle, 10 h), and B5V + A0V (bottom, 36 h). Left: individual components, with the hotter star in red. Right: combined signal (black) and brighter component alone (dashed red).}}
    \label{ClassBinFig}
\end{figure*}

\rev{We first consider detached binaries containing two main-sequence stars. To reduce the importance of tidal distortion and mass transfer, we adopt periods of approximately twice the limiting Roche-lobe period. Opposing orbital velocities can partially cancel the beaming signals of similar components; we therefore examine systems with unequal masses and temperatures (Fig.~\ref{ClassBinFig}).}

\begin{table*}[h!]
    \centering
    \begin{tabular}{lr|r|r|r|r}
    \hline\hline
        Parameter &&M0V star&K0V star& A0V star &B5V star \\
    \hline
        Mass &$[\si{M}_\odot]$&$0.45$&$0.90$& $2.25$ & $4.40$\\
        Radius &$[\si{R}_\odot]$&$ 0.50$&$1.00 $& $2.10 $ & $3.00 $\\
        Temperature &$[\si{K}]$&$ 3\ 900$&$5\ 200 $& $ 9\ 400$ & $15\ 500 $ \\
         \hline
    \end{tabular}
    \caption{\rev{Adopted parameters of the main-sequence components, following \citet{mikulas-krticka} (pp. 49--50).}}
    \label{AntlikesystemTab}
\end{table*}

According to \cite{mikulas-krticka} we chose several candidates of main-sequence stars, see Table~\ref{AntlikesystemTab}. In calculations, we utilized two possible combinations of temperature. The first was quite a different set of effective temperatures -- B5V + M0V, the period set to 10 hours and the photometric filter set to $\lambda\in(183,193)$ nm, which leads to a larger ratio of masses for main-sequence stars. Owing to its lower mass, the cooler companion exhibits a larger orbital velocity around the binary centre of mass. However, the more dominant star in terms of the luminosity is the hotter component with a much smaller radial velocity, so the effect is not profound: min-to-max variation of $\sim 0.0016$ mag. The second possible case is to find a component with the different temperature and the similar mass to obtain the variation, but still not to obtain a significant reduction of the effect due to the luminosity of the less bright component. Possible combinations consist of K0V + M0V stars with the orbital period of 10 hours in the photometric filter $\lambda\in(573,583)$ nm and B5V + A0V components with the orbital period of 36 hours in the filter $\lambda\in(183,193)$ nm. For these setups, we generally obtain a higher effect with a min-to-max range of $\sim0.0030$ mag and $\sim0.0040$ mag, respectively.

\rev{We assume spherical stars without limb darkening and isolate the Doppler contribution, neglecting eclipses, tidal distortions, and irradiation. The passband centre is selected using Eqs.~(\ref{Wien}) and (\ref{Tsys}). The limiting period should satisfy the Roche-lobe constraint for both stars. The adopted periods are listed above.}

\subsubsection{X-ray binaries}
For the X-ray binaries, the setup is dynamically quite similar to the previous cases since even the X-ray binaries usually consist of a compact source and an evolved star or a main-sequence star. Even if the temperature of the compact companion is much higher, the surface of an X-ray component is much smaller than the surface of the ordinary star, leading to the ordinary star still outshining the X-ray source in the optical domain. However, the X-ray source, of course, prevails in the X-ray part of the spectrum. Hence, it is natural to study such a system in the more energetic electromagnetic domain. We will use the wavelength range of the Astronomical Roentgen Telescope X-ray Concentrator \citep[ART-XC; 5--30~keV;][]{2018AstL...44...67M}. As a representative candidate, we chose a high-mass X-ray binary (HMXB), Cen X-3; see the adopted parameters in Table~\ref{ParCen3}.
\begin{table}[h!]
    \centering
    \caption{Orbital elements and the parameters of components. The index O6-7 II-III denotes the donor star and the X index denotes the X-ray source. Component masses and orbital elements (orbital period and the inclination of the system) were adopted from \citet{1999MNRAS.307..357A}, the donor radius and the effective temperature were adopted from \citet{1994ApJ...435..756B}, the radius and the effective temperature of the neutron star follow \citet{2023ApJ...950..129N} and \citet{1971ApJ...167L..67G}, the accretion rate $\dot M_\text{acc}$ was adopted from \citet{1975MNRAS.172..483J}, and the inner $R_\text{in}$ and the outer $R_\text{out}$ radius of the accretion disc were obtained from \citet{tugay2009xmmnewtonobservationsxraypulsar}. Other orbital elements were set to zero.}
    \label{ParCen3}
    \begin{tabular}{l|r}
    \hline\hline
        \multicolumn{2}{l}{Parameters of components}  \\
    \hline
        $M_\text{O6-7 II-III}$ & $20.50\ \si{M}_\odot$ 
        \\
        $M_\text{X}$ & $1.21\ \si{M}_\odot$ 
        \\
        $R_\text{O6-7 II-III}$ & $12.00\ \si{R}_\odot$
        \\
        $R_\text{X}$ & $9.18\ \si{km}$ 
        \\
        $T_\text{O6-7 II-III}$ & $39\,000\ \si{K}$
        \\
        $T_\text{X}$ & $3.3 \times 10^7\ \si{K}$
        \\
        $\dot M_\text{acc}$ & $\approx3 \times 10^{-9}\ \si{M_\odot\cdot yr^{-1}}$
        \\
        $R_\text{in}$ & $4\ 500\ \si{km}$
        \\
        $R_\text{out}$ & $4.05\times10^5\ \si{km}$
\\        
         \hline
         \multicolumn{2}{l}{Orbital Elements} \\
         \hline
         $P$& $2.09\ \si{d}$ 
         \\
         
         $e$& $\approx0$ 
\\
         
         $i$& $70.2\degree$ 

\\
         
         $\omega$& set $0\degree$ 
         \\
         
         $\Omega$& set $0\degree$ 
\\
         \hline
    \end{tabular}

\end{table}

\begin{figure}[h!]
    \centering
    \includegraphics[width=\linewidth]{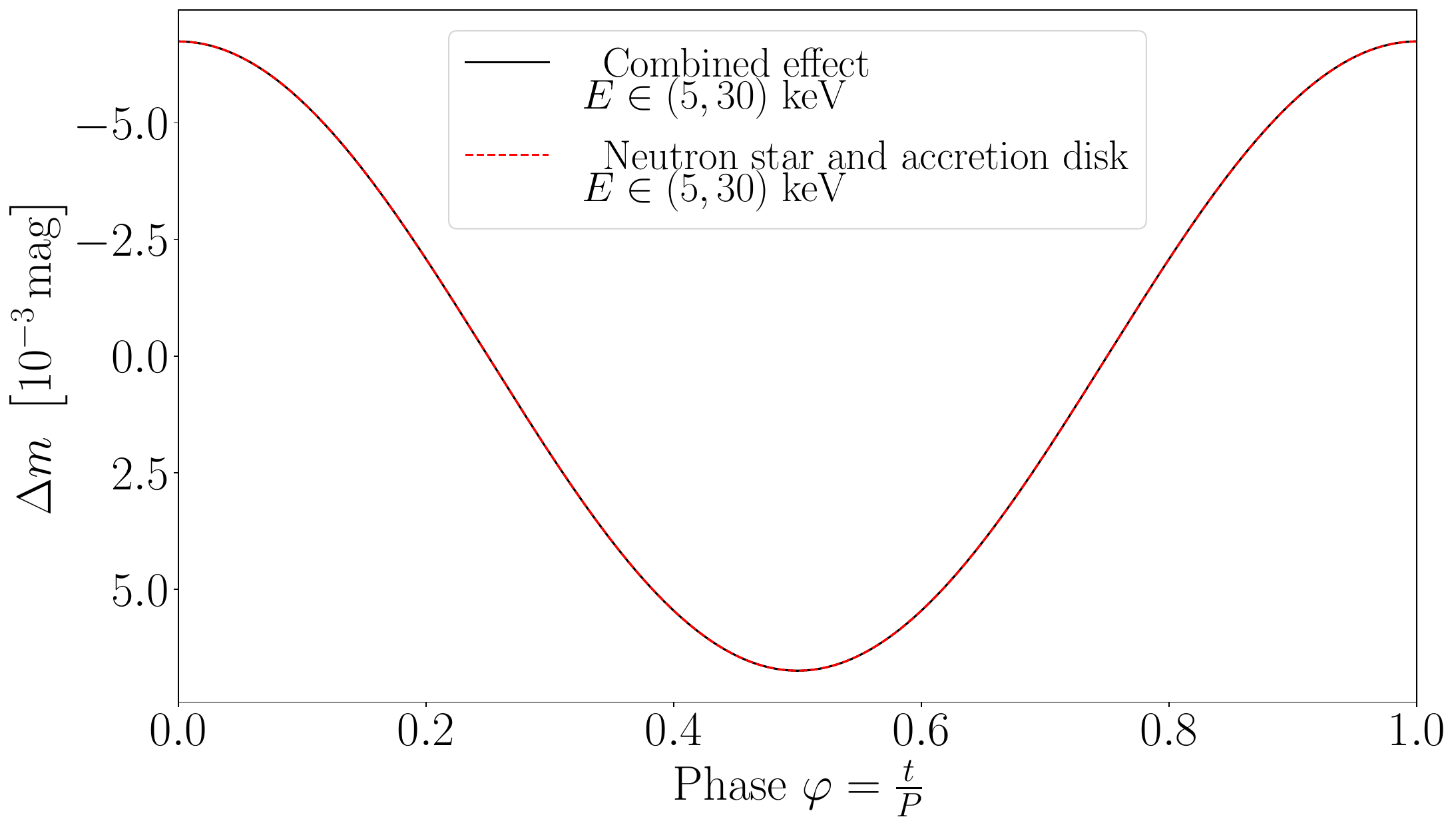}
    \caption{Phase curve of variations compared to the static case of Cen X-3. The black line corresponds to the combined effect of both components, whereas the red dashed line shows the effect for the neutron star and the surrounding accretion disc.}
    \label{CenX-3Fig}
\end{figure}

\rev{We consider the 5--30 keV energy band, in which the compact source dominates over the donor photosphere. The illustrative model of the neutron star and surrounding disc yields a peak-to-peak amplitude of 0.0135 mag (Fig.~\ref{CenX-3Fig}). This estimate is conditional on the adopted thermal spectrum.}

\rev{Other potential targets include Cyg X-1, Sco X-1, and BP Cru \citep{Vyskocil2026thesis}. The amplitude depends on the emitting component's orbital velocity, spectral shape, and fractional contribution to the selected band. Accretion-driven variability, eclipses, wind absorption, and pulsations may dominate the observed X-ray light curves. The thermal model used here is illustrative; quantitative predictions require the observed X-ray continuum and instrumental response.}

\subsection{\rev{Galactic centre objects}}
Galactic nuclei often host at least one supermassive black hole (SMBH), which dominates the gravitational potential inside its sphere of influence with the radius $r_{\rm h}\simeq GM_{\bullet}/\sigma_{\star}^2\sim 1.7\,(M_{\bullet}/4\times 10^6\,M_{\odot})(\sigma_{\star}/100\,{\rm km\,s^{-1}})^{-2}{\rm pc}$, where $\sigma_{\star}$ is the velocity dispersion within the galactic bulge--spheroid \citep{2013degn.book.....M}. Such an object strongly influences the surrounding objects within $r_{\rm h}$, specifically stars, the circumnuclear medium (gas and dust filaments), as well as compact remnants. A large difference in the masses of objects compared to the mass of the SMBH results in high orbital velocities and possibly high radial velocities. Recently, among the most studied orbiting objects of the Milky Way Galactic centre are S stars and peculiar dusty G objects. We quantify the effect for the S2 star and the G2 object. The orbital elements and the parameters of each object are listed in Table~\ref{ParSG2}. These two objects were chosen due to their highly eccentric trajectories and relatively inclined orbits. Moreover, both objects represent different categories since the S2 star is a hot stellar object, while the G2 object belongs to cold, dusty, yet compact objects that likely contain a dust-embedded stellar companion, whose emission may contribute significantly to the $K$-band luminosity. Furthermore, their effective temperatures provide two different insights into how effectively we can observe them in the $K$ band, which is the most frequent near-infrared filter used for the Galactic centre observations.

\begin{table}[h]
    \centering
    \caption{The parameters of the S2 star were obtained from \cite{2017ApJ...847..120H} and the orbital parameters from \cite{2020A&A...636L...5G}. Both the trajectory and the G2 object parameters were obtained from \cite{2025A&A...704A...7P}. The temperature was obtained from \cite{2024arXiv241000304Z}.}
    \label{ParSG2}

    \begin{tabular}{l|rr}
    \hline\hline
        Parameters & \multicolumn{1}{c}{S2 star} & \multicolumn{1}{c}{G2 object} \\
    \hline
        Mass & $13.80\ \si{M}_\odot$ 
         &$3\ \si{M}_\text{Earth}+M_\text{star}$ 
\\
        Temperature & $28\ 000\ \si{K}$  &        
\makecell{Dust: $\sim600\ \si{K}$\\
$K$ band: $\sim3\,000\ \si{K}$} \\
         \hline
         &\multicolumn{2}{c}{Orbital Parameters} \\
         \hline
         $P$& 16$\ \si{yr}$ &102$\ \si{yr}$
\\
         $e$& $0.885$ &$0.965$
\\
         $i$& $135\degree$ &$121\degree$
\\
         $\omega$& $66\degree$ &$94\degree$
\\
         $\Omega$&$228\degree$ &$64\degree$\\
         \hline
    \end{tabular}

\end{table}

\begin{figure}[h!]
    \centering
    \includegraphics[width=\linewidth]{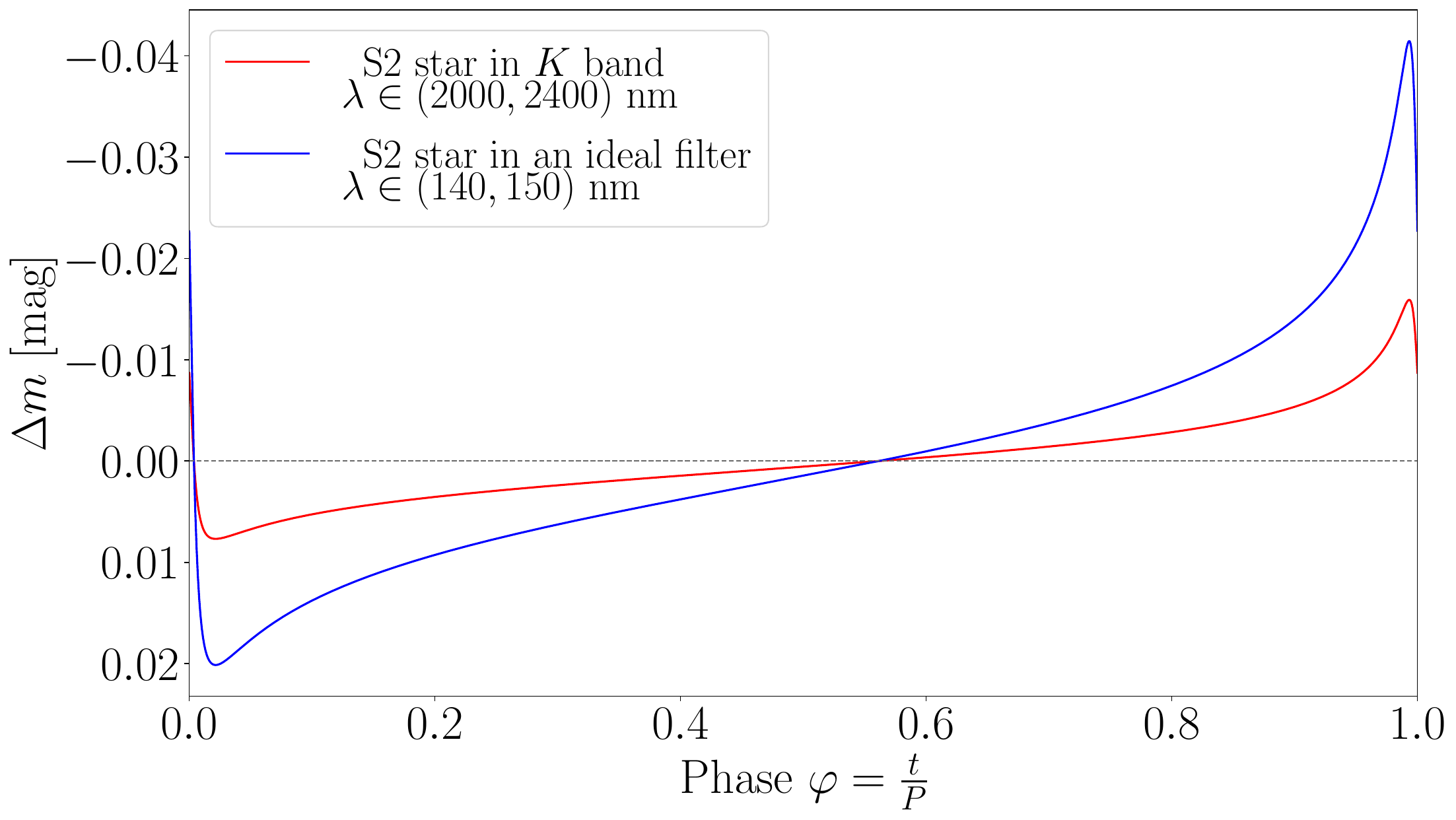}
    \caption{Phase curve of the S2 star modelled in two different photometric filters. The red line corresponds to the $K$ band while the blue line is an ideal filter in the range $\lambda\in(140,150)$ nm.}
    \label{S2Fig}
\end{figure}
\begin{figure}[h!]
    \centering
    \includegraphics[width=\linewidth]{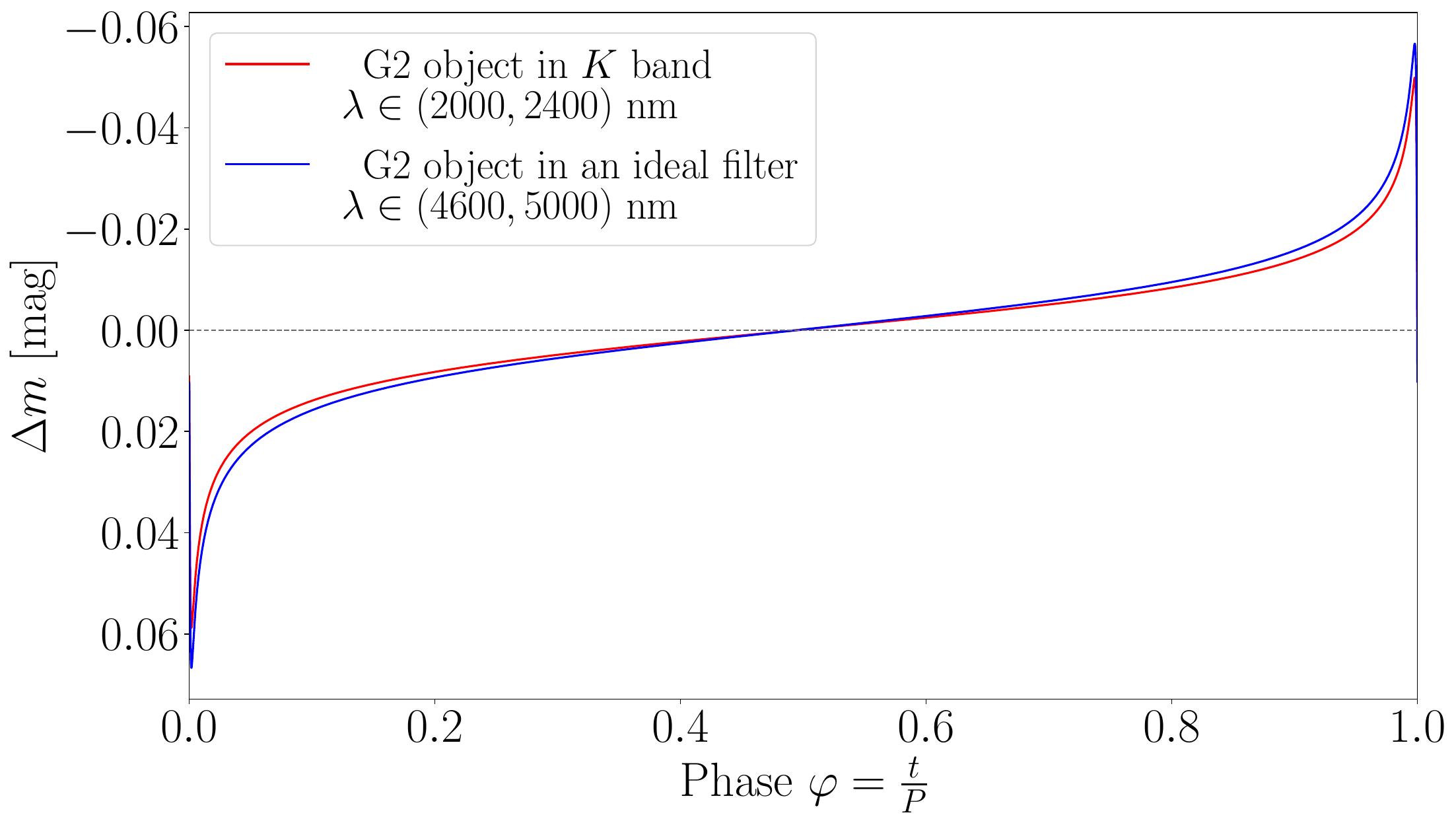}
    \caption{Phase curve of the G2 object modelled in two different photometric filters. The red line corresponds to the $K$ band while the blue line is an ideal filter in the range $\lambda\in(4\,600,5\,000)$ nm.}
    \label{G2Fig}
\end{figure}
\rev{For S2, the predicted peak-to-peak variation is 0.0616 mag in the ultraviolet and 0.0236 mag in the $K$ band (Fig.~\ref{S2Fig}). The latter is more relevant observationally because of extinction towards the Galactic centre. The illustrative G2 curves yield 0.1087 mag in the $K$ band and 0.1233 mag at 4.6--5.0~$\mu$m (Fig.~\ref{G2Fig}). These predictions depend sensitively on the adopted spectrum: warm dust and a possible embedded stellar component can contribute differently to the near-infrared flux. The quoted amplitudes span the entire orbit; shorter observing campaigns are most sensitive to rapid changes around pericentre. Intrinsic variability, extinction, and source confusion may complicate detection.}

\subsection{\rev{Detectability of dormant black-hole binaries}}
\label{Observing invisible black holes}

The theory described in Sect. \ref{HBH} motivates us to search for the highest velocities and the smallest possible orbital periods. These orbital parameters are highly dependent on the compactness of the object. The Roche lobe is generally defined by the masses of the components. However, the secondary component can be a main-sequence star with $1\ \si{M_\odot}$ or a red giant with the same mass. The radius for both cases is substantially different.

\subsubsection{\rev{Main-sequence companions}}
For an unevolved companion still on the main sequence, the period is naturally shorter, since the star is more dense. The Roche lobe radius is more compact since the matter is concentrated in a smaller volume. This means that the star can orbit much closer, which leads to a shorter minimum period and a higher maximum orbital velocity.
\begin{figure}[h!]
    \centering
    \includegraphics[width=\linewidth]{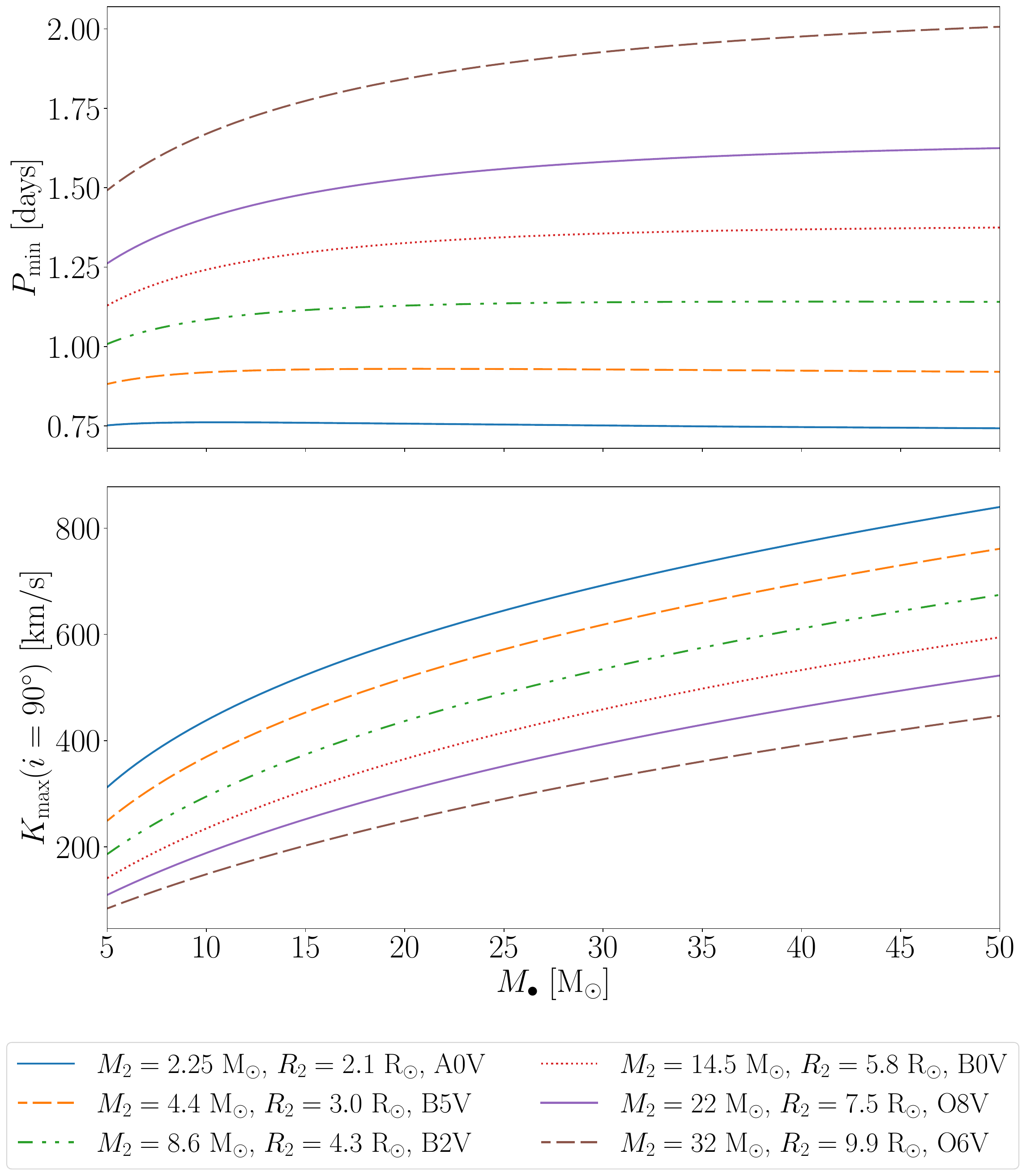}
    \caption{The upper panel shows orbital periods for Main-Sequence stars at their limits orbiting the stellar black hole (SBH) with the mass $M_\bullet$ without a Roche-lobe overflow. The lower panel depicts their corresponding radial velocities. The $x$-axis shows the mass of the SBH. The graph is plotted for various spectral types of main-sequence stars (see the legend). }
    \label{PaRVMS}
\end{figure}
\rev{Figure~\ref{PaRVMS} shows that compact main-sequence companions can have limiting orbital periods of order a day and high orbital velocities. The spectral types represent illustrative dynamical configurations, not predictions of their occurrence rates. Formation of close black-hole binaries depends on mass transfer, common-envelope evolution, mass loss, and natal kicks. The stellar parameters follow \citet{mikulas-krticka}.}

\subsubsection{\rev{Hot supergiant companions}}
Since stars are evolving, the more massive the star is, the less time it will spend on the main sequence. Then, it is reasonable to study post-main-sequence stars orbiting SBHs, such as in the system Cygnus~X-1 \citep{2011ApJS..193...24S}. 
\begin{figure}[h!]
    \centering
    \includegraphics[width=\linewidth]{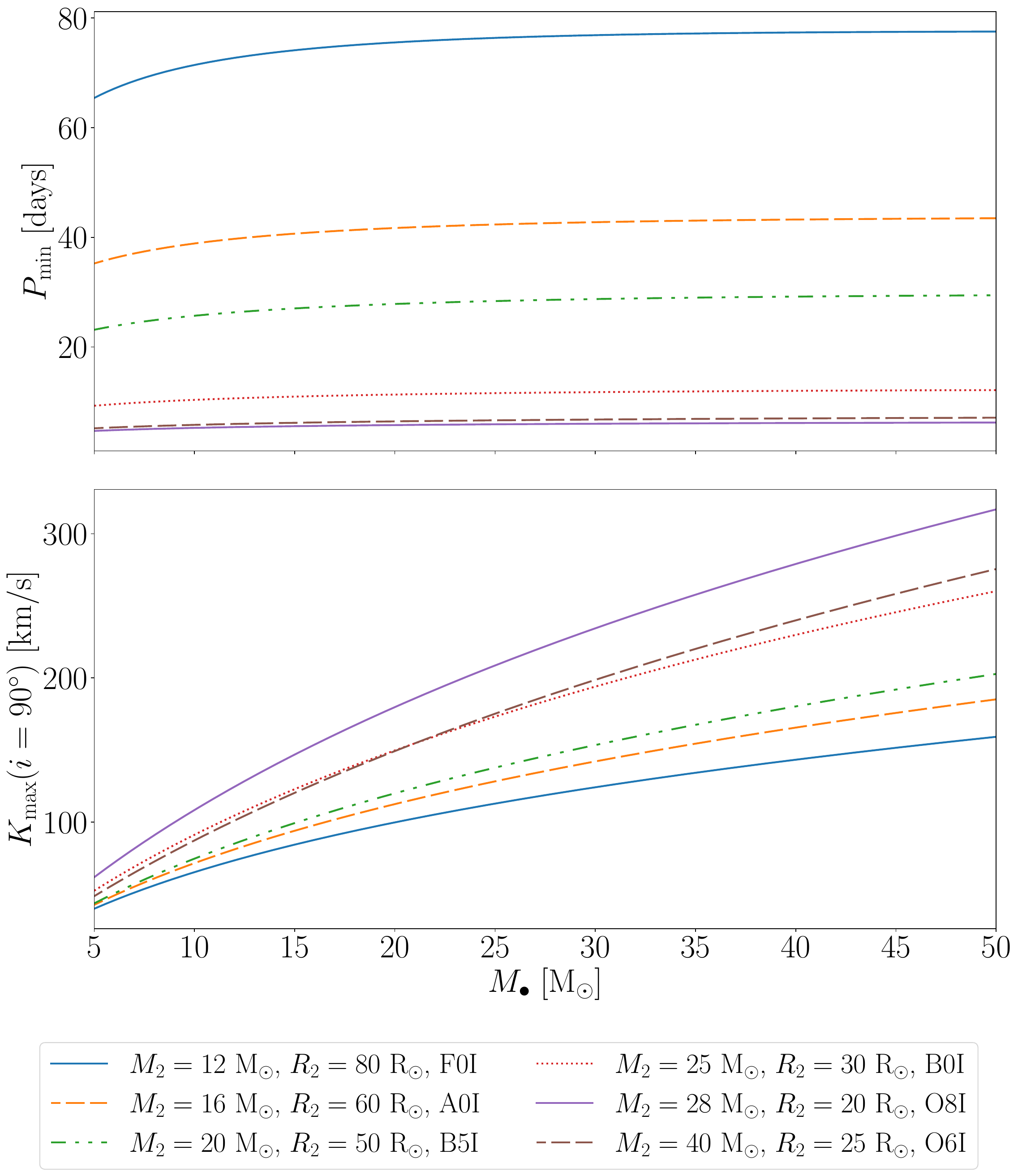}
    \caption{The upper panel shows orbital periods for post-main-sequence stars - hot supergiants, at their limits orbiting the SBH without a Roche-lobe overflow, and the lower one shows their radial velocities. The graph is plotted for various spectral types of post-main-sequence stars - hot supergiants.}
    \label{PaRVPMS}
\end{figure}
\rev{Hot supergiants generally require larger separations than compact main-sequence companions (Fig.~\ref{PaRVPMS}). Their predicted beaming amplitudes depend on the selected passband. Stellar parameters follow \citet{mikulas-krticka-hot}. Radiatively driven winds may sustain accretion even in detached systems; whether the resulting X-ray luminosity is detectable depends on wind properties, separation, and accretion efficiency.}

\subsubsection{\rev{Giant companions}}
\rev{Following core hydrogen exhaustion, low- and intermediate-mass stars expand as they evolve towards the giant branch. Their lower mean densities increase the minimum separation required to avoid Roche-lobe overflow.}
\begin{figure}[h!]
    \centering
    \includegraphics[width=\linewidth]{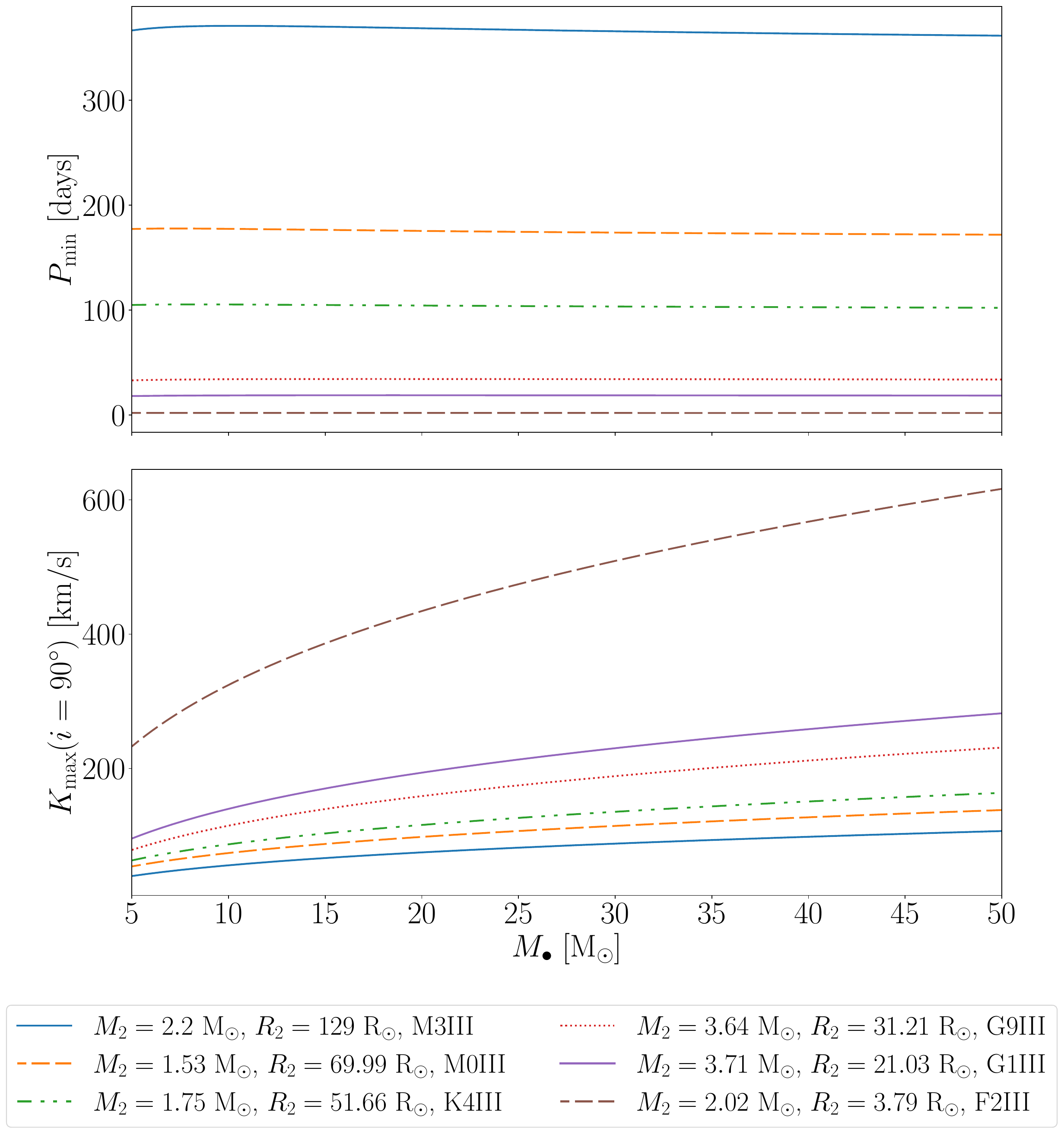}
    \caption{The same as in Figs. \ref{PaRVMS} and \ref{PaRVPMS} but for the stellar parameters corresponding to cold giants.}
    \label{PaRVPMSCG}
\end{figure}
\rev{Figure~\ref{PaRVPMSCG} illustrates the range of limiting periods and velocities for giants. Cooler, extended giants typically have velocities of order $10^2\,{\rm km\,s^{-1}}$, whereas compact giants may reach higher velocities. Long observing baselines and intrinsic stellar variability complicate detection. The adopted stellar parameters follow \citet{2018AJ....155...30B}, specifically for $\beta$ Cas, $\varepsilon$ Leo, $\gamma$ Per, $\beta$ Cnc, $\lambda$ Dra, and 34 Boo.}

\subsubsection{\rev{Red supergiant companions}}
\label{RedSg}

\rev{Massive stars may evolve into red supergiants with extended envelopes and low mean densities, imposing stringent constraints on the minimum separation of detached binaries. We adopt representative parameters from \citet{2005ApJ...628..973L,2006ApJ...645.1102L} for HD 205349, LMC 143877, LMC 146126, HD 306799, HD 15687, and LMC 135720.}
\begin{figure}[h!]
    \centering
    \includegraphics[width=\linewidth]{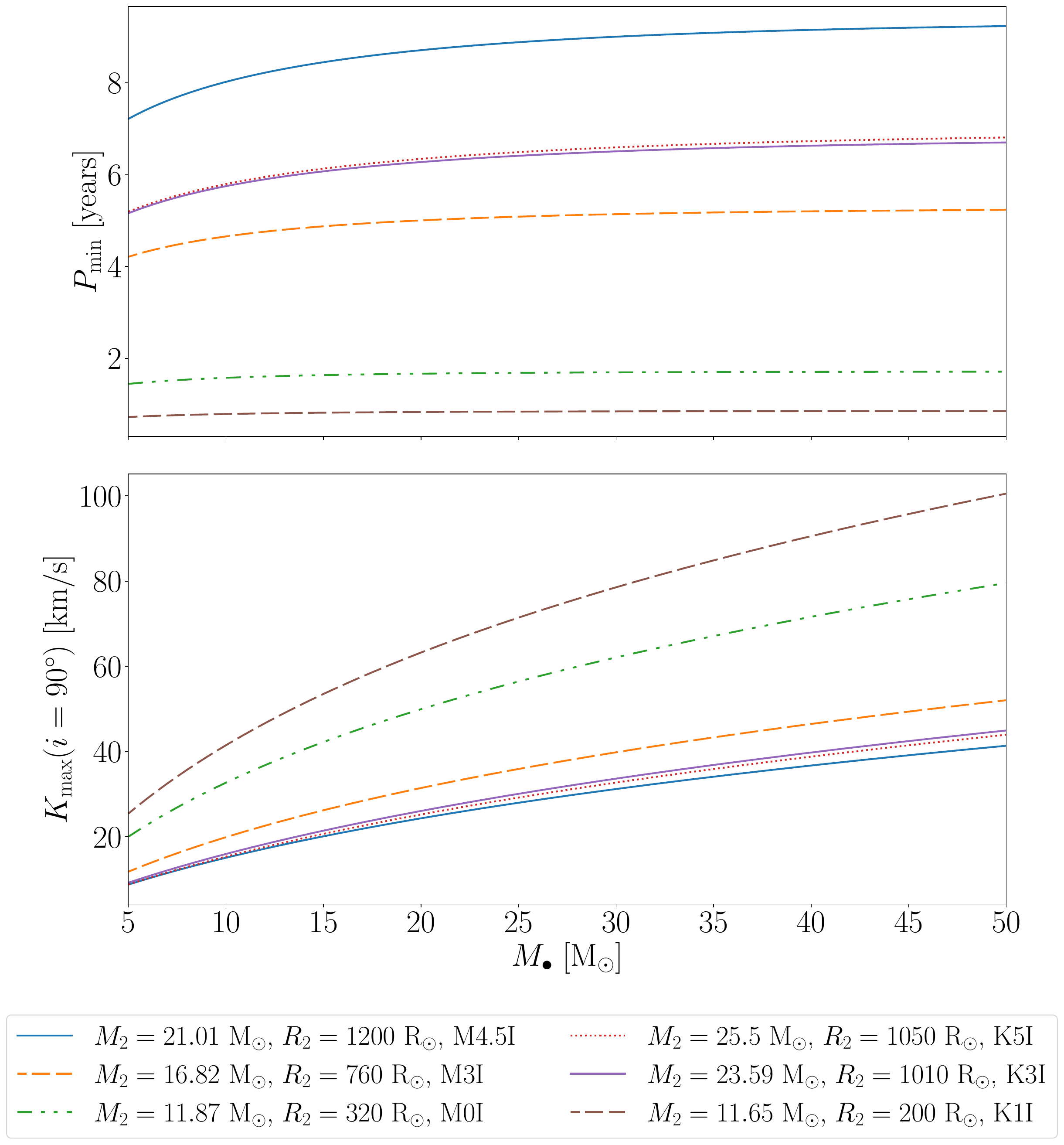}
    \caption{The same as in Figs. \ref{PaRVMS} and \ref{PaRVPMS} but for the stellar parameters corresponding to red supergiants.}
    \label{PaRVPMSCSg}
\end{figure}
In~Fig.~\ref{PaRVPMSCSg}, we can see that the minimum orbital periods are not expected to be under one year. Due to the small density of red supergiants, even the orbital velocities will not reach 100 $\si{km\cdot s^{-1}}$. For the coldest red supergiants, the orbital velocity is comparable with the orbital velocities of stars hosting an exoplanetary system (see Subsection~\ref{subsec_stars_exoplanets}).

\subsection{\rev{Planet-hosting stars}}
\label{subsec_stars_exoplanets}
In Sect. \ref{RedSg}, we derived radial velocities of only a few kilometres per second. Now a new question arises concerning exoplanetary systems and the relevance of such an effect. For the range of effective temperatures of host stars $T\in(4\,000-7\,000)\ \si{K}$ \citep{2018A&A...620A..58S} and their orbital radial velocities up to $2\ \si{km\cdot s^{-1}}$ \citep{2005ApJ...622.1102F} we can predict expected variations.
\begin{figure}[h!]
    \centering
    \includegraphics[width=\linewidth]{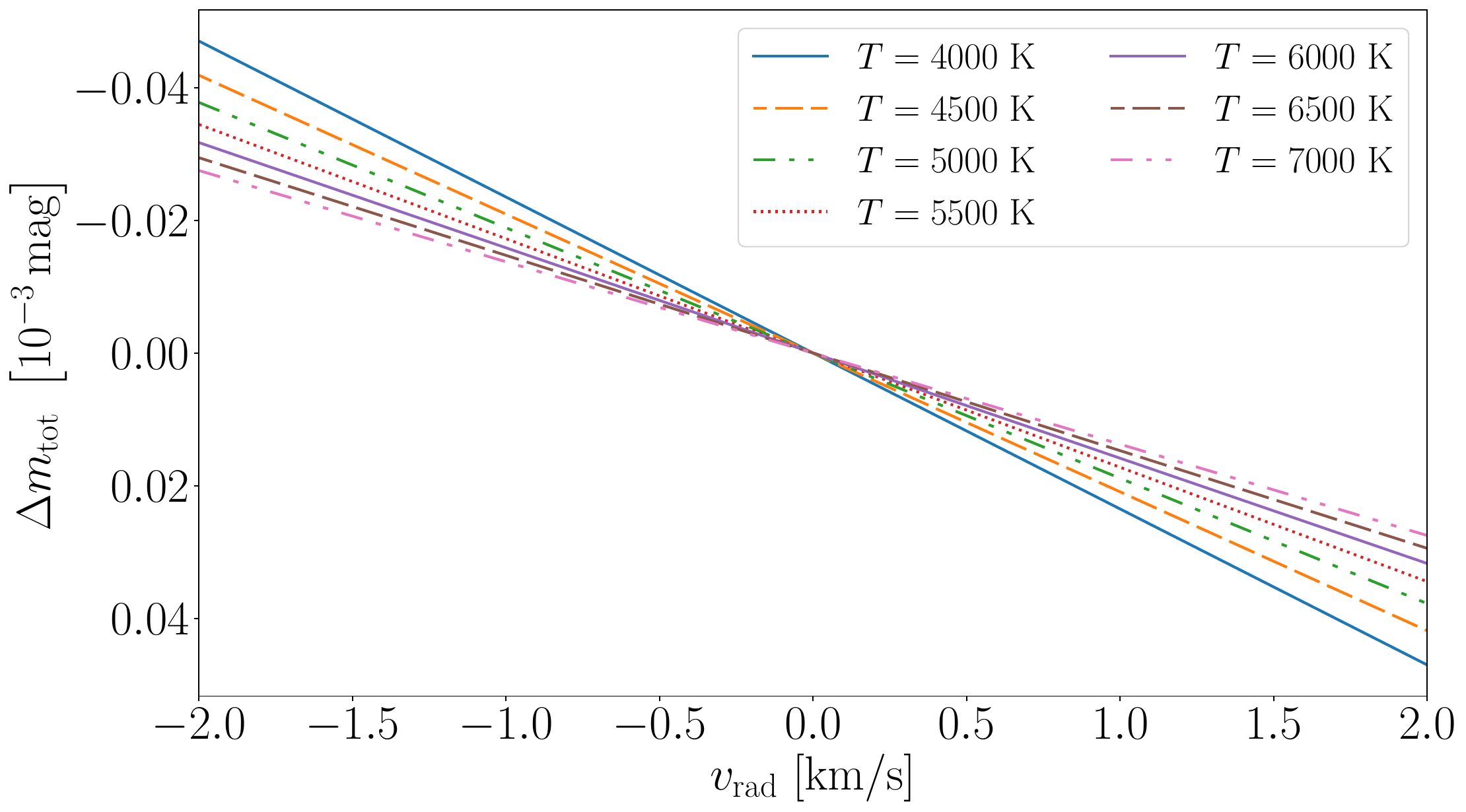}
    \caption{The relation between the total change of apparent magnitude  $\Delta m_\text{tot}$ and the radial velocity $v_\text{rad}$ corresponding to stars hosting exoplanets. The calculations are performed for the photometric filter corresponding to the wavelength range of $\lambda\in(550,560)$ nm for various effective temperatures of the stars in the range of $T\in(4\,000,7\,000)$ K. Each temperature corresponds to a different line style and a colour according to the legend.}
    \label{ExoplanetsFig}
\end{figure}
\rev{For the adopted temperatures and radial-velocity semi-amplitudes up to $2\,{\rm km\,s^{-1}}$, the predicted magnitude deviations are of order $10^{-5}$--$10^{-4}$ mag (Fig.~\ref{ExoplanetsFig}). Such signals may be accessible to precision space photometry when multiple orbital cycles are combined, complementing transit and spectroscopic measurements.}

\section{Discussion} \label{sec:discussion}

\rev{The predicted amplitudes motivate precision photometric monitoring, particularly around pericentre passages of Galactic centre objects. Near-infrared observations with facilities such as the ELT \citep{2023ConPh..64...47P} may be valuable, although achievable precision depends on crowding, brightness, exposure time, and instrumental stability.

Space-based ultraviolet missions such as ULTRASAT \citep{2024ApJ...964...74S}, QUVIK \citep{2024SSRv..220...11W,2024SSRv..220...24K,2024SSRv..220...29Z}, and UVEX \citep{2021arXiv211115608K} could probe the wavelength dependence of beaming in hot stars. Optical and near-infrared facilities, including the Vera C. Rubin Observatory's Legacy Survey of Space and Time \citep{2019ApJ...873..111I} and TESS \citep{2015JATIS...1a4003R}, may be suitable for cooler or extinguished sources. Actual sensitivity depends on photon statistics, cadence, throughput, and systematic noise. Gaia astrometry offers complementary orbital constraints.

For X-ray binaries, phase-resolved observations with ART-XC or XMM-Newton \citep{2001A&A...365L...1J} may help isolate the orbital signal. Pulsar timing provides independent radial-motion information. High systemic velocities can also modify observed pulse frequencies and intensities without altering the intrinsic magnetic field. Neglecting these effects may bias inferred physical parameters.

In close binaries, Doppler beaming competes with ellipsoidal modulation, irradiation, eclipses, and intrinsic stellar variability. For circular orbits, beaming contributes primarily at the orbital frequency and is phase-shifted relative to irradiation, whereas ellipsoidal modulation is predominantly at twice the orbital frequency. Multi-band photometry and phase-resolved spectroscopy can help disentangle these contributions.

Photometric beaming alone cannot establish the black-hole nature of an unseen companion. If the beaming coefficient and flux dilution are known, an inferred radial-velocity semi-amplitude $K_\star$ and period $P$ constrain the mass function
\begin{equation*}
 f(M_\bullet)=\frac{PK_\star^3(1-e^2)^{3/2}}{2\pi G}
 =\frac{M_\bullet^3\sin^3 i}{(M_\bullet+M_\star)^2}.
\end{equation*}
Spectroscopic and astrometric follow-up is necessary to constrain the companion mass and nature.

Our blackbody spectra and rectangular passbands isolate the dependence on temperature and velocity. Real stellar spectra contain absorption and emission features, particularly in narrow ultraviolet bands, which may substantially change the beaming coefficient. Future calculations using stellar atmosphere spectra and instrumental response functions will improve predictions for specific targets.}

\section{Conclusions} \label{sec:conclusion}

\rev{We investigated wavelength-dependent Doppler-induced photometric variability in stellar and compact-object systems. Our main conclusions are:
\begin{itemize}
\item The fractional response of thermal emitters increases towards short wavelengths, but the decreasing photon flux in the Wien regime limits detectability. Passbands near the spectral maximum provide a useful starting point rather than a universal optimum.
\item In unresolved binaries, opposing orbital velocities can partially cancel the component signals. The amplitude depends on mass ratio, flux ratio, and spectral shape. Representative main-sequence binaries yield several millimagnitudes of peak-to-peak variability.
\item In X-ray binaries, the compact accretor may dominate the X-ray beaming signal. Our illustrative Cen X-3 model yields approximately 0.014 mag in the 5--30 keV band, conditional on the assumed spectrum.
\item For the S2 star in the Galactic centre, we obtain a peak-to-peak variation of approximately 0.024 mag in the $K$ band. Dusty G objects in the same region may exhibit a larger fractional response depending on their spectra. Pericentre passages are particularly favourable for monitoring rapid changes.
\item Roche-lobe constraints provide limiting orbital periods and velocities for detached black-hole binaries. Compact main-sequence companions generally permit shorter periods and higher velocities than evolved stars. Precision photometry can complement spectroscopy and astrometry in identifying candidate dormant black-hole binaries.
\end{itemize}}

\begin{acknowledgements}
MZ is grateful for the support of the GA\v{C}R Junior Star grant no. GM24-10599M ``Stars in galactic nuclei: interrelation with massive black holes''. \rev{We are grateful to} Profs. J. Krtička and Z. Mikulášek, whose comments led to the improvement of the original manuscript.

The following software was applied in the analysis presented in this work: 
     \textit{Matplotlib} \citep{Hunter:2007},
       \textit{NumPy} \citep{harris2020array}, 
    \textit{SciPy} \citep{virtanen2020scipy}.
    
\end{acknowledgements}

\bibliography{bibliography}



\end{document}